\documentclass[lettersize,journal]{IEEEtran}

\usepackage{amsmath,amsfonts}
\usepackage{array}
\usepackage[caption=false,font=normalsize,labelfont=sf,textfont=sf]{subfig}
\usepackage{textcomp}
\usepackage{stfloats}
\usepackage{url}
\usepackage{verbatim}
\usepackage{graphicx}
\usepackage{cite}

\usepackage{amssymb}
\usepackage{amsthm}
\usepackage{algorithm}
\usepackage{algpseudocode}
\usepackage{booktabs}
\usepackage{multirow}
\usepackage{tabularx}
\usepackage{xspace}
\usepackage[hidelinks]{hyperref}

\def\etal{\textit{et al.}\xspace}

\def\eg{\textit{e.g.,}\xspace}

\def\OurN{\textsl{ServiceDebt}\xspace}
\def\pressuretwo{PRESSURE-2\xspace}
\def\pressurethree{PRESSURE-3\xspace}

\begin{document}
\title{\OurN: Mitigating Load-State Aliasing for Prefix-Cached Distributed LLM Inference Services}
\author{Dihong Luo and Chaocan Xiang*%
\vspace{-0.9cm}
\thanks{This work was supported in part by the XXXX.}%
\thanks{Dihong Luo and Chaocan Xiang are with the College of Computer Science, Chongqing University, Chongqing 401331, China (e-mail: xiangchaocan@cqu.edu.cn). (Corresponding author: Chaocan Xiang.)}%
}

\maketitle

\begin{abstract}
Prefix caching reduces redundant prefill computation in distributed large language model (LLM) inference services, yet routers must balance cache locality against concurrent in-flight interference. Under continuous batching, routers summarizing worker load with coarse scalars suffer from \emph{load-state aliasing}, mapping distinct execution states onto nearly identical values. Under matched remaining-token pressure, raising background concurrency from one to four requests increases probe time-to-first-token (TTFT) by $68\%$ ($176.3$ to $295.8$~ms). Moreover, aggregate pressure and concurrency alone cannot capture how active batches drain across upcoming iterations. We therefore propose \OurN, which decouples idle cache-dependent base cost from execution-induced \emph{service debt}---estimated from aggregate pressure, concurrency, remaining-work distribution, and request age---paired with an out-of-distribution fallback guard. Evaluated on vLLM against scalar token-pressure routing, \OurN lowers Qwen3-8B interference-estimation mean absolute error from $175.0$ to $27.3$~ms, and reduces closed-loop p95 TTFT by $8.7\%$ and p95 end-to-end latency by up to $28.5\%$. Integrated with the prefix-aware router Preble-E2, \OurN further cuts its p99 TTFT by $7.2\%$ and raises $300$-ms TTFT service-level objective attainment to $78.2\%$ (versus $69.3\%$ under token pressure).
\end{abstract}


\section{Introduction}
\label{sec:introduction}

\IEEEPARstart{L}{arge} language model (LLM) inference services underpin a growing range of interactive cloud applications, including multi-turn conversational assistants, tool-augmented agents, and document-centric analytics~\cite{kwon2023vllm,qin2025mooncake,yao2025cacheblend}.
Across these workloads, requests frequently share long prompt prefixes---such as dialogue histories, system specifications, or shared corpora---spanning thousands of tokens~\cite{zheng2024sglang,gim2024promptcache}.
Repeatedly prefilling shared contexts consumes substantial GPU computation and inflates time-to-first-token (TTFT); on an NVIDIA A100 GPU, recomputing a 12K-token prefix incurs over $1{,}000$~ms of extra prefill latency compared with reusing cached key-value (KV) states.
At the same time, interactive services must meet stringent latency service-level objectives (SLOs) while sustaining high cluster goodput~\cite{crankshaw2020inferline,gujarati2020clockwork,lin2025serving,liao2026dopd}.
In distributed deployments where cached KV states reside on specific workers, purely affinity-driven routing maximizes cache hits~\cite{liu2025lmcache} but concentrates traffic onto popular instances, whereas load-only policies (\eg Round Robin or Least Load) balance queues at the cost of repeated prefill recomputation.

Modern LLM serving engines execute requests via iteration-level continuous batching, paged KV caches, IO-aware attention kernels, and chunked or preemptive scheduling~\cite{yu2022orca,kwon2023vllm,dao2024flashattention2,ye2025flashinfer,agrawal2024sarathi,wu2026fastserve}.
At the cluster layer, execution-centric systems mitigate contention through prefill--decode disaggregation~\cite{patel2024splitwise,zhong2024distserve,liao2026dopd}, live KV-cache migration~\cite{sun2024llumnix}, or interference-aware placement~\cite{shubha2024usher}.
Complementarily, representative prefix-aware routers directly trade off cache locality against worker load during request dispatch~\cite{srivatsa2025preble,qin2025mooncake,yuan2026dualmap}.
For instance, Preble~\cite{srivatsa2025preble} combines prompt-tree reuse with historical and instantaneous load accounting, Mooncake~\cite{qin2025mooncake} estimates recomputation and queueing delays, and DualMap~\cite{yuan2026dualmap} selects between two prompt-hashed candidates under SLO-aware load thresholds.
Despite their distinct locality mechanisms, representative routers rely on coarse workload summaries---such as queue length, active-request count, or aggregate remaining-token pressure---to quantify instantaneous worker contention.

While inexpensive to maintain online, scalar load summaries discard how unfinished work is distributed across concurrent requests, inducing a routing failure mode we term \emph{load-state aliasing}: distinct in-flight execution states map to nearly identical load values despite imposing markedly different interference before the first token is generated.
In a controlled measurement with an identical $8{,}208$-token cached prefix, a one-request state and a four-request state retain $1{,}836.6$ and $1{,}832.2$ remaining tokens, respectively, yet probe TTFT increases from $176.3$ to $295.8$~ms ($1.68\times$).
Crucially, augmenting aggregate pressure $P$ with active concurrency $N$ resolves only part of this ambiguity.
Consider two workers both serving $N=4$ active requests with $P=1{,}000$ remaining tokens: Worker~A holds $\{250, 250, 250, 250\}$, whereas Worker~B holds $\{10, 10, 10, 970\}$.
Under unit-progress decoding, Worker~B finishes three requests within $10$ iterations and drops to single-request contention, whereas Worker~A sustains four-way batch contention for $250$ iterations.
Because $(P, N)$ fixes only cumulative work and initial batch width without determining intermediate batch evolution, the fundamental bottleneck lies in \emph{execution-state representation} rather than scalar penalty tuning.

Our key observation is that the interference experienced by an incoming request depends on how co-resident requests drain and compete for batch capacity across upcoming execution iterations, which is reflected in the distributional \emph{shape} of remaining work and the residence \emph{age} of active requests.
To isolate this effect from cache locality, we define \emph{service debt} as the additional delay that an incoming request incurs before its first token due to the execution of in-flight requests, relative to its latency on an idle worker with the same cache state.
For example, a worker offering high prefix reuse ($20$~ms idle cost) but carrying $150$~ms of service debt yields a $170$~ms expected TTFT, making it inferior to a less cached worker with a $60$~ms idle cost and $30$~ms of service debt ($90$~ms total).
Importantly, estimating service debt eliminates the need for internal engine simulation, as active-set shape and request age can be tracked directly from router-local dispatch-to-completion lifecycle metadata.

Translating this observation into an online distributed router entails two technical challenges:
\begin{enumerate}
    \item \textit{Compact, configuration-adaptive debt estimation:} A worker's active request set varies in size and has no natural ordering, while routing decisions sit on the latency-critical path. Moreover, the marginal predictive gain of concurrency versus finer work-shape statistics depends on model size and batching dynamics. The router must extract a fixed-dimensional, order-invariant state in sub-millisecond time without double-counting load already reflected in cache-cost models.
    \item \textit{Reliable routing under closed-loop feedback:} Online routing alters the worker states observed by subsequent arrivals, creating two closed-loop risks. First, near saturation, a learned estimator can encounter concurrency levels outside its calibrated support; in our Qwen3-8B tests at $8$~requests/s, unguarded extrapolation inflates p95 end-to-end latency from $7{,}503.7$ to $9{,}557.1$~ms and peak concurrency from $40.0$ to $53.2$. Second, myopically minimizing instantaneous delay can steer traffic away from prefix-warm workers and erode long-term locality; on Qwen3-4B at $8$~requests/s, standalone learned routing lowers the prefix-token hit ratio from $99.4\%$ to $94.7\%$, degrading p95 TTFT despite $8\times$ lower offline estimation error.
\end{enumerate}

To address these challenges, we propose \OurN, an interference-aware routing framework with an out-of-distribution (OOD) fallback policy for prefix-cached distributed LLM inference services.
For an incoming request $r$ and candidate worker $i$ at time $t$, \OurN decomposes the routing score into two orthogonal terms:
\begin{equation}
    \mathrm{Score}_i(r,t)
    =
    \underbrace{C^{\mathrm{base}}_i(r)}_{\text{Idle base cost}}
    \;\;+\;\;
    \underbrace{\widehat{D}_i(t)}_{\text{Service debt}},
    \label{eq:score_overview}
\end{equation}
where $C^{\mathrm{base}}_i(r)$ captures the cache-dependent base latency on an idle worker and $\widehat{D}_i(t)$ estimates the service debt induced by active requests.
To compute $\widehat{D}_i(t)$, we design \pressurethree, a lightweight permutation-invariant representation~\cite{zaheer2017deepsets,lee2019settransformer} that summarizes aggregate pressure $P$, cardinality $N$, remaining-work dispersion and tail statistics, and request age in under $0.5$~ms, paired with a compact gradient-boosted regressor.
To improve routing robustness near saturation, \OurN applies a whole-decision OOD guard: whenever any candidate worker exceeds calibrated concurrency bounds, the entire dispatch decision falls back deterministically to analytic token-pressure routing, maintaining consistent routing scores across candidates and mitigating backlog amplification under heavy load.
Finally, {\OurN}'s instantaneous debt estimator integrates cleanly into history-aware routers such as Preble-E2~\cite{srivatsa2025preble}, combining accurate short-term interference estimation with long-horizon locality preservation.

In summary, this paper makes three main contributions:
\begin{enumerate}
    \item \textit{Characterization of load-state aliasing.} We identify and experimentally isolate load-state aliasing in prefix-cached distributed LLM routing, demonstrating a $1.68\times$ TTFT divergence under matched aggregate token pressure and analytically showing under a stylized batch-service model that aggregate work and concurrency $(P, N)$ cannot uniquely determine batch-dependent service debt.
    \item \textit{Shape-aware service debt estimation.} We formulate service debt to decouple idle cache-dependent cost from execution interference and design \pressurethree to summarize active-set pressure, cardinality, remaining-work distribution, and request age from router-local lifecycle metadata. On a $1{,}920$-state Qwen3-8B dataset, \pressurethree cuts held-out scenario mean absolute error (MAE) from $175.0$ to $27.3$~ms ($0.981$ Spearman correlation) and retains strong accuracy ($18.4$~ms vs.\ $148.4$~ms MAE) after recalibration on Qwen3-4B.
    \item \textit{Robust online routing and system evaluation.} We implement \OurN with a whole-decision OOD fallback policy on vLLM and evaluate it across two- and four-GPU clusters against six heuristic and prefix-aware baselines, including DualMap-SLO and Preble-E2. Under contention, \OurN reduces p95 TTFT by $8.7\%$ and p95 end-to-end latency by $14.0\%$ (two workers) and $28.5\%$ (four workers) over token-pressure routing without throughput loss; integrated with Preble-E2, it prevents locality drift, cuts p99 TTFT by up to $7.2\%$, and improves $300$-ms TTFT-SLO attainment from $69.3\%$ to $78.2\%$.
\end{enumerate}

The remainder of this paper is organized as follows.
Section~\ref{sec:related} reviews related work.
Section~\ref{sec:background} introduces prefix-cached LLM serving and motivates load-state aliasing through empirical and analytical studies.
Section~\ref{sec:design} presents the \OurN architecture, \pressurethree representation, and online fallback and composition mechanisms.
Section~\ref{sec:evaluation} evaluates estimation accuracy, closed-loop latency, scalability, and routing overhead.
Finally, Section~\ref{sec:conclusion} concludes the paper.

\section{Related Work}
\label{sec:related}

In this section, we review prior work across three areas: execution-engine and disaggregated cluster scheduling, prefix caching and locality-aware request routing, and interference estimation with set-state representations. Table~\ref{tab:related_work} summarizes how \OurN differs from representative approaches across key online routing dimensions.

\begin{table*}[t]
\caption{Comparison of Representative LLM Serving and Interference-Aware Scheduling Approaches}
\label{tab:related_work}
\centering
\begin{tabular*}{\textwidth}{@{\extracolsep{\fill}}lcccc@{}}
\toprule
\textbf{References} & \textbf{Workload / Interference Signal} & \textbf{Prefix Affinity} & \textbf{In-Flight Shape} & \textbf{Online Closed-Loop Control} \\
\midrule
USHER~\cite{shubha2024usher} & Operator GPU compute--memory profile & $\times$ & $\times$ & $\checkmark$ \\
DistServe~\cite{zhong2024distserve} & Phase-split prefill and decode rates & $\times$ & $\times$ & $\times$ \\
Lin \etal~\cite{lin2025serving} & Pipeline-stage throughput and SLO slack & $\times$ & $\times$ & $\checkmark$ \\
DOPD~\cite{liao2026dopd} & Dynamic P/D capacity--goodput ratio & $\times$ & $\times$ & $\checkmark$ \\
Llumnix~\cite{sun2024llumnix} & Scalar virtual KV-block headroom & $\times$ & $\times$ & $\checkmark$ \\
Vidur~\cite{agrawal2024vidur} & Offline simulated iteration-level batch trace & $\times$ & $\checkmark$ & $\times$ \\
SGLang~\cite{zheng2024sglang} & Single-engine radix-tree prefix match & $\checkmark$ & $\times$ & $\times$ \\
Mooncake~\cite{qin2025mooncake} & Analytic prefill plus scalar queue TTFT & $\checkmark$ & $\times$ & $\checkmark$ \\
DualMap~\cite{yuan2026dualmap} & Dual-hash pending-token TTFT threshold & $\checkmark$ & $\times$ & $\checkmark$ \\
Preble~\cite{srivatsa2025preble} & Scalar active load plus sliding-window history & $\checkmark$ & $\times$ & $\checkmark$ \\
\textbf{Ours (\OurN)} & Decoupled idle base cost plus active-set shape debt & $\checkmark$ & $\checkmark$ & $\checkmark$ \\
\bottomrule
\end{tabular*}
\vspace{-0.5cm}
\end{table*}

\subsection{Execution-Engine and Disaggregated Cluster Scheduling}
\label{subsec:related_execution}

Modern LLM serving engines substantially improve single-instance GPU efficiency through iteration-level continuous batching in Orca~\cite{yu2022orca}, paged KV-cache management in vLLM~\cite{kwon2023vllm}, IO-aware and customizable attention kernels~\cite{dao2022flashattention,dao2024flashattention2,ye2025flashinfer}, and structured generation runtimes~\cite{zheng2024sglang,dong2025xgrammar}. Complementary model-level techniques reduce per-instance latency and memory footprints via tensor or pipeline parallelism~\cite{narayanan2021megatron,aminabadi2022deepspeed,zheng2022alpa}, weight quantization~\cite{frantar2023optq}, and offloading~\cite{sheng2023flexgen}. Because interleaving long prompts with ongoing token generation causes severe latency spikes, Sarathi-Serve~\cite{agrawal2024sarathi} splits prompts into chunked prefills piggybacked onto decode batches, while FastServe~\cite{wu2026fastserve} introduces iteration-level preemptive scheduling to mitigate head-of-line blocking within a worker.

At the cluster level, several architectures alleviate resource contention by reorganizing execution across instances. Splitwise~\cite{patel2024splitwise} and DistServe~\cite{zhong2024distserve} disaggregate compute-intensive prefill and memory-bound decode onto separate GPU pools, and DOPD~\cite{liao2026dopd} dynamically adapts prefill-to-decode instance ratios under workload fluctuations to maximize SLO goodput. Other distributed frameworks enforce fine-grained pipeline stage SLO budgets~\cite{lin2025serving}, optimize locality-aware model loading and elastic scaling in serverless clusters~\cite{fu2024serverlessllm,hu2025deepserve}, or perform live cross-instance KV-state migration via virtual-memory headroom in Llumnix~\cite{sun2024llumnix}. While these systems optimize intra-engine scheduling, phase disaggregation, or post-dispatch migration, replicated prefix-cached services still require a lightweight dispatch layer that accurately estimates co-resident batch interference before forwarding each request.

\subsection{Prefix Caching and Locality-Aware Request Routing}
\label{subsec:related_prefix}

Shared prompt contexts create major computation savings when KV states are retained across requests. Within an inference engine or storage hierarchy, RadixAttention in SGLang~\cite{zheng2024sglang} and ChunkAttention~\cite{ye2024chunkattention} organize prefix KV blocks in tree or chunk structures, while Prompt Cache~\cite{gim2024promptcache} and CacheBlend~\cite{yao2025cacheblend} extend reuse to modular or retrieval-augmented contexts. Systems such as CacheGen~\cite{liu2024cachegen} and LMCache~\cite{liu2025lmcache} further compress and stream KV states across network and enterprise storage tiers.

In distributed clusters where cached prefixes reside on specific workers, global routers must reconcile cache affinity with load balance~\cite{elmeleegy2025dynamo,srivatsa2025preble}. Mooncake~\cite{qin2025mooncake} estimates candidate serving latency by summing analytic prefill recomputation and queueing delays, rejecting requests predicted to breach TTFT SLOs. Preble~\cite{srivatsa2025preble} tracks global prompt-tree reuse alongside an instantaneous prefill/decode load heuristic and a sliding historical demand window to balance exploitation and exploration. DualMap~\cite{yuan2026dualmap} maps each prompt prefix to two candidate replicas via dual hashing and switches to the lighter-loaded replica when pending-token TTFT exceeds an SLO threshold. Although these representative routers account for request token lengths, their instantaneous contention signals collapse active workloads into scalar summaries (\eg active counts, pending tokens, or aggregate remaining-token pressure), exposing dispatch decisions to load-state aliasing under continuous batching. Rather than replacing long-horizon locality and historical load controllers such as Preble, \OurN provides a decoupled, shape-aware instantaneous debt signal that composes directly with them.

\subsection{Interference Estimation and Set-State Representation}
\label{subsec:related_interference}

Performance predictability and interference-aware resource control have been widely studied in cloud and ML serving~\cite{crankshaw2020inferline,qiao2021pollux,meng2026base}. Clockwork~\cite{gujarati2020clockwork} achieves predictable tail latency by enforcing deterministic DNN operator execution, whereas USHER~\cite{shubha2024usher} profiles operator GPU compute and memory demands to avoid co-location interference. In cloud autoscaling, BASE~\cite{meng2026base} combines ensemble workload prediction with online error correction to sustain SLO attainment under traffic bursts. However, autoregressive LLM inference differs fundamentally from fixed-graph DNN serving: active batch width evolves iteration by iteration as concurrent requests with heterogeneous remaining budgets enter and drain. Full-stack simulators such as Vidur~\cite{agrawal2024vidur} capture these batch dynamics by emulating operator and scheduler steps offline, confirming that active-set trajectories govern TTFT, yet discrete-event simulation is too costly to run per candidate on a sub-millisecond online routing path.

Summarizing a worker's unordered, variable-length active request set without engine simulation naturally calls for a permutation-invariant representation~\cite{qi2017pointnet,zaheer2017deepsets,lee2019settransformer}. While neural set encoders such as Deep Sets~\cite{zaheer2017deepsets} and Set Transformer~\cite{lee2019settransformer} offer expressive learned embeddings, invoking neural encoders per candidate worker adds online routing overhead and does not necessarily outperform structured statistics across serving configurations. As summarized in Table~\ref{tab:related_work}, \OurN bridges prefix-locality awareness, active-set shape modeling, and closed-loop online robustness by decoupling idle cache-dependent base cost from sub-millisecond \pressurethree summary statistics and confining learned predictions within a whole-decision OOD fallback guard.

\section{Background and Motivation}
\label{sec:background}

\makeatletter
\@ifundefined{proposition}{\newtheorem{proposition}{Proposition}}{}
\makeatother

\subsection{Prefix-Cached LLM Serving and Routing Tradeoff}
\label{subsec:bg_prefix}

Autoregressive LLM inference executes in two distinct resource regimes: \emph{prefill} and \emph{decode}~\cite{kwon2023vllm,yuan2024llmunveiled}.
During prefill, the engine processes all prompt tokens in parallel to populate key-value (KV) states across attention layers; this stage is typically compute-bound and dominates time-to-first-token (TTFT).
During decode, the engine generates output tokens sequentially, repeatedly reading model weights and growing KV caches from GPU memory; this stage is predominantly memory-bandwidth-bound.
To sustain high GPU utilization, modern engines such as Orca~\cite{yu2022orca}, vLLM~\cite{kwon2023vllm}, and Sarathi-Serve~\cite{agrawal2024sarathi} employ iteration-level continuous batching and chunked prefill, interleaving prompt chunks of newly arrived requests with active decode steps in shared execution iterations.

\begin{figure*}[t]
    \centering
    \includegraphics[width=\textwidth]{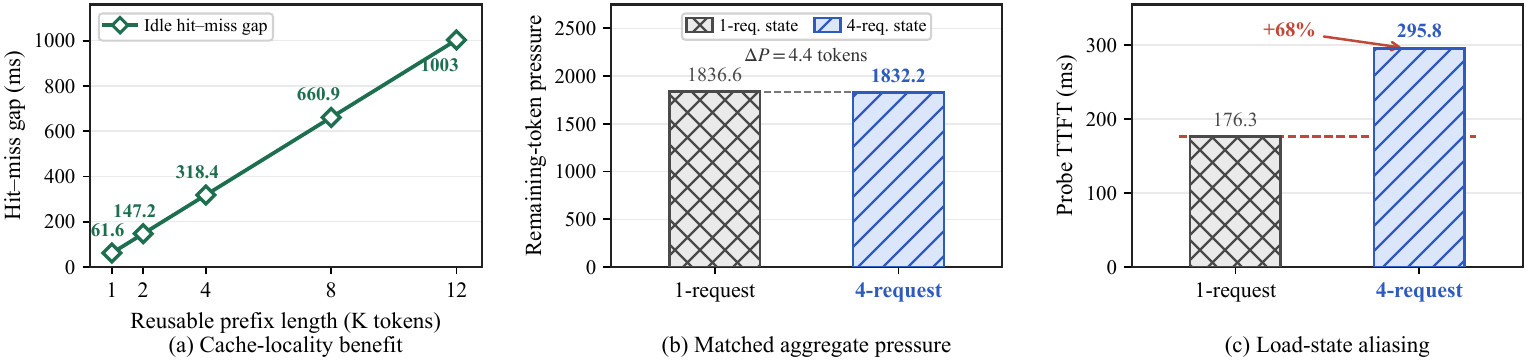}
    \vspace{-0.7cm}
    \caption{Empirical motivation for request-shape-aware routing on Qwen3-8B. (a) Idle cache-hit versus cache-miss TTFT gap grows rapidly with reusable prefix length, making locality highly valuable for long contexts. (b) One-request and four-request background states are matched to nearly identical aggregate remaining-token pressure ($\Delta P = 4.4$~tokens). (c) Despite matched pressure and an identical $8{,}208$-token cached prefix, probe TTFT rises from $176.3$ to $295.8$~ms ($+68\%$), exposing load-state aliasing.}
    \label{fig:motivation}
    \vspace{-0.4cm}
\end{figure*}

Meanwhile, interactive LLM workloads exhibit substantial prompt overlap across requests: multi-turn conversations append queries to shared dialogue histories~\cite{gao2024cachedattention}, agentic workflows reuse long system and tool specifications~\cite{zheng2024sglang,gim2024promptcache}, and retrieval-augmented services issue multiple queries over common document contexts~\cite{jin2025ragcache}.
Prefix caching exploits this structure by retaining computed KV blocks in worker memory and bypassing redundant prefill computation on subsequent prefix hits~\cite{qin2025mooncake,liu2025lmcache}.
As measured on our Qwen3-8B vLLM testbed (NVIDIA A100-80GB GPUs) in Fig.~\ref{fig:motivation}(a), the idle TTFT gap between a cache hit and a cache miss grows nearly linearly with reusable prefix length---rising from $61.6$~ms at $1{,}024$ tokens and $147.2$~ms at $2{,}048$ tokens to $318.4$~ms at $4{,}096$ tokens, $660.9$~ms at $8{,}192$ tokens, and $1{,}003.4$~ms at $12{,}288$ tokens.

In a distributed serving cluster $\mathcal{W}=\{1,\dots,M\}$, however, cached KV blocks reside locally on specific workers, creating a fundamental tension between \emph{cache affinity} and \emph{workload contention}~\cite{srivatsa2025preble,yuan2026dualmap}.
Always routing to the highest-affinity worker maximizes KV reuse but concentrates traffic onto instances holding popular prefixes, inducing severe queue buildup.
Conversely, purely load-balancing policies equalize request counts across replicas but frequently dispatch requests to cache-cold workers, forfeiting hundreds of milliseconds of prefill savings.

Representative prefix-aware routers~\cite{srivatsa2025preble,qin2025mooncake,yuan2026dualmap} navigate this tradeoff by combining cache-reuse estimates with compact worker-load summaries.
Given a candidate worker $i$ executing an active request set $\mathcal{A}_i(t)$ at decision time $t$, a token-aware load metric aggregates unfinished work as
\begin{equation}
    P_i(t)
    =
    \sum_{q\in\mathcal{A}_i(t)}
    \hat{w}_q(t),
    \label{eq:pressure}
\end{equation}
where $\hat{w}_q(t)$ denotes the estimated remaining token work of active request $q$.
Compared with raw active-request cardinality $N_i(t)=|\mathcal{A}_i(t)|$, aggregate remaining-token pressure $P_i(t)$ accounts for request-size heterogeneity, distinguishing a single long request from a single short request.
Nevertheless, scalar summation in~\eqref{eq:pressure} is a many-to-one mapping: an active set $\{4{,}000\}$ and an active set $\{1{,}000, 1{,}000, 1{,}000, 1{,}000\}$ yield the exact same pressure $P_i(t)=4{,}000$ despite having markedly different active-batch widths and memory-bandwidth demands.

\subsection{Empirical Isolation of Load-State Aliasing}
\label{subsec:bg_aliasing}

To test whether scalar load aggregation distorts online latency estimation, we conduct a controlled microbenchmark on a two-worker Qwen3-8B vLLM deployment.
We first warm a target worker with an $8{,}208$-token reusable prefix.
We then inject background traffic onto that worker to construct two distinct in-flight states---a single long background request ($N=1$) versus four concurrent shorter background requests ($N=4$)---and arm a probe request inside the router sharing the cached $8{,}208$-token prefix.
The router dispatches the probe once decision-time remaining-token pressure enters the matched target window, without issuing speculative copies.

\begin{table}[t]
\caption{Controlled Matched-Pressure Microbenchmark on Qwen3-8B}
\vspace{-0.2cm}
\label{tab:matched_pressure}
\centering
\setlength{\tabcolsep}{2pt}
\begin{tabular*}{\columnwidth}{@{\extracolsep{\fill}}lcccc@{}}
\toprule
{\scriptsize\textbf{Workload State}} & {\scriptsize$N$} & {\scriptsize\textbf{Pressure (tokens)}} & {\scriptsize\textbf{Cached (tokens)}} & {\scriptsize\textbf{Probe TTFT (ms)}} \\
\midrule
One-request shape  & $1$ & $1{,}836.6$ & $8{,}208$ & $176.3$ \\
Four-request shape & $4$ & $1{,}832.2$ & $8{,}208$ & $295.8$ \\
\midrule
Difference ($\Delta$) & $+3$ & $-4.4$ & $0$ & $+119.5$ ($1.68\times$) \\
\bottomrule
\end{tabular*}
\vspace{-0.4cm}
\end{table}

As summarized in Fig.~\ref{fig:motivation}(b) and Table~\ref{tab:matched_pressure}, the two background states expose nearly identical aggregate token pressure at dispatch ($1{,}836.6$ versus $1{,}832.2$~tokens, a $0.24\%$ difference) and identical prefix reuse ($8{,}208$ cached tokens).
Yet, as shown in Fig.~\ref{fig:motivation}(c), probe TTFT jumps from $176.3$~ms under the one-request state to $295.8$~ms under the four-request state---an increase of $119.5$~ms ($1.68\times$).

This experiment isolates \emph{load-state aliasing}: distinct concurrent execution states collapse onto virtually indistinguishable scalar load summaries while imposing substantially different pre-first-token interference.
Physically, under continuous batching and paged attention, four co-resident active requests widen each execution batch and amplify per-iteration KV-cache memory reads and scheduling contention experienced while the incoming probe processes its uncached suffix.
From a routing standpoint, a $119.5$~ms estimation error is large enough to overturn locality decisions: it exceeds the entire $61.6$~ms cache-hit savings of a $1{,}024$-token prefix and approaches the $147.2$~ms savings of a $2{,}048$-token prefix (Fig.~\ref{fig:motivation}(a)), causing a scalar-pressure router to misrank cache-warm and cache-cold workers.

\subsection{Analytical Insufficiency of Pressure and Concurrency}
\label{subsec:bg_formal}

Because the two states in Table~\ref{tab:matched_pressure} differ in active-request count $N$, a natural question is whether augmenting aggregate pressure $P$ with cardinality $N$ suffices to determine worker interference.
We analyze a stylized batch-dependent service model to show that while $(P, N)$ removes single-versus-multi-request aliasing, it still fails to uniquely determine how active batch contention evolves over upcoming iterations.

Let $\mathcal{S}=\{r_1,\dots,r_N\}$ with $r_j\in\mathbb{Z}_{>0}$ denote the remaining token budgets of active background requests on a worker at a routing instant.
Under unit-progress decoding rounds $k\in\mathbb{Z}_{\ge 0}$, the active background batch width remaining after $k$ rounds is
\begin{equation}
    B_{\mathcal{S}}(k)
    =
    \sum_{j=1}^{N}\mathbf{1}[r_j>k],
    \label{eq:active_trajectory}
\end{equation}
where $\mathbf{1}[\cdot]$ is the indicator function.
Equation~\eqref{eq:active_trajectory} yields two immediate geometric identities:
\begin{equation}
    B_{\mathcal{S}}(0)=N,
    \qquad
    \sum_{k=0}^{\infty}B_{\mathcal{S}}(k)
    =
    \sum_{j=1}^{N}r_j
    =
    P.
    \label{eq:area_identity}
\end{equation}
Thus, cardinality $N$ fixes only the initial intercept of the batch-width trajectory $B_{\mathcal{S}}(k)$, whereas aggregate pressure $P$ fixes only the total area under the trajectory curve.
Neither quantity uniquely determines intermediate batch widths across a finite pre-first-token window.

Suppose an arriving request requires $H\ge 2$ co-scheduled rounds before emitting its first token (\eg across queued or chunked-prefill iterations), and incurs an incremental per-round latency cost $\tau(b)$ when $b$ background requests are co-resident, where $\tau(b+1)>\tau(b)$ reflects batch-width contention.
The cumulative pre-first-token interference debt over $H$ rounds is
\begin{equation}
    D_H(\mathcal{S})
    =
    \sum_{k=0}^{H-1}
    \tau\!\left(B_{\mathcal{S}}(k)\right).
    \label{eq:stylized_debt}
\end{equation}

\begin{proposition}[Insufficiency of $(P, N)$]
\label{prop:pn_insufficiency}
Under any batch-dependent round cost $\tau(\cdot)$ satisfying $\tau(b+1)>\tau(b)$, there exist active-request states $\mathcal{S}_a$ and $\mathcal{S}_b$ with identical aggregate work $P_a=P_b$ and identical concurrency $N_a=N_b$ such that $D_H(\mathcal{S}_a)\neq D_H(\mathcal{S}_b)$.
\end{proposition}

\begin{proof}
Consider $H=2$ and two active states $\mathcal{S}_a=\{2,2\}$ and $\mathcal{S}_b=\{1,3\}$, which share $P_a=P_b=4$ and $N_a=N_b=2$.
Evaluating~\eqref{eq:active_trajectory} over rounds $k\in\{0,1\}$ gives $(B_{\mathcal{S}_a}(0), B_{\mathcal{S}_a}(1))=(2,2)$, whereas $(B_{\mathcal{S}_b}(0), B_{\mathcal{S}_b}(1))=(2,1)$ because the $1$-token request in $\mathcal{S}_b$ completes after round $0$.
Substituting into~\eqref{eq:stylized_debt} yields $D_2(\mathcal{S}_a)=2\tau(2)$ and $D_2(\mathcal{S}_b)=\tau(2)+\tau(1)$.
By strict monotonicity of $\tau(\cdot)$, $D_2(\mathcal{S}_a)-D_2(\mathcal{S}_b)=\tau(2)-\tau(1)>0$.
\end{proof}

Proposition~\ref{prop:pn_insufficiency} scales directly to realistic batch regimes: under $P=1{,}000$ and $N=4$, a skewed state $\{10, 10, 10, 970\}$ drains three co-runners within $10$ rounds and drops to single-request contention, whereas a balanced state $\{250, 250, 250, 250\}$ sustains four-way contention for $250$ rounds.
At the same time,~\eqref{eq:area_identity}--\eqref{eq:stylized_debt} clarify why the marginal utility of finer work-shape features is \emph{configuration- and regime-dependent}:
\begin{enumerate}
    \item \textit{Short-tail draining and phase heterogeneity:} When short remaining requests complete within the pre-first-token window ($\min_j r_j < H$), work dispersion and ranked/tail statistics distinguish fast-draining batches from persistent wide batches. Orthogonal to remaining token counts, request residence \emph{age} further indicates whether an in-flight request recently arrived (likely consuming compute-heavy prefill chunks) or has entered steady-state decoding.
    \item \textit{Long-horizon persistence:} Conversely, when every active request outlives the arriving probe's pre-first-token window ($\min_j r_j \ge H$, as often occurs on smaller, faster models with brief probe prefills), $B_{\mathcal{S}}(k)=N$ for all $0\le k<H$. In that regime, exposing concurrency $N$ alongside $P$ captures the primary interference jump, while finer dispersion statistics offer smaller marginal gains.
\end{enumerate}
Note that~\eqref{eq:stylized_debt} is an analytical abstraction rather than an exact timing simulator of vLLM; it rules out universal $(P,N)$ sufficiency without implying that any fixed summary vector is minimal across all engines.

\subsection{Closed-Loop Routing Dynamics and Design Implications}
\label{subsec:bg_requirements}

Bridging active-set state representation to an online distributed router introduces system-level constraints beyond offline TTFT regression:

\begin{enumerate}
    \item \textit{Orthogonal separation of locality cost and service debt:} Analytic cost models (\eg token-pressure routers) already embed load penalties into their latency formulas. Adding a learned interference term onto a load-coupled base score would double-count active contention. The router must evaluate cache-dependent base cost under an idle worker condition ($P=0$) and combine it additively with execution-induced service debt.
    \item \textit{Sub-millisecond, metadata-only state construction:} Reconstructing exact batch trajectories via discrete-event engine simulation~\cite{agrawal2024vidur} or multi-worker speculative probing incurs prohibitive CPU latency or wasted GPU compute. Instead, the router needs a fixed-dimensional, permutation-invariant active-set summary~\cite{zaheer2017deepsets} derived solely from router-local dispatch, completion, and failure events.
    \item \textit{Protection against closed-loop OOD extrapolation and locality drift:} Online routing forms a feedback loop in which current dispatch decisions shape future worker states~\cite{sun2024llumnix,wu2026fastserve}. Under heavy offered load, concurrency can exceed the offline calibration range ($N_i(t)>N_{\mathrm{cal}}$), where unconstrained regression extrapolation amplifies queue backlogs, while penalizing only out-of-range workers mixes incompatible analytic and learned score scales. Furthermore, greedily chasing small instantaneous debt differences can divert requests away from prefix-warm workers and erode long-term KV-cache hit ratios. These dynamics motivate pairing whole-decision OOD fallback protection with composability inside history-aware prefix schedulers~\cite{srivatsa2025preble}, guiding the design of \OurN in Section~\ref{sec:design}.
\end{enumerate}

\section{System Model and Architecture}
\label{sec:design}

\begin{figure*}[t]
    \centering
    \includegraphics[width=\textwidth]{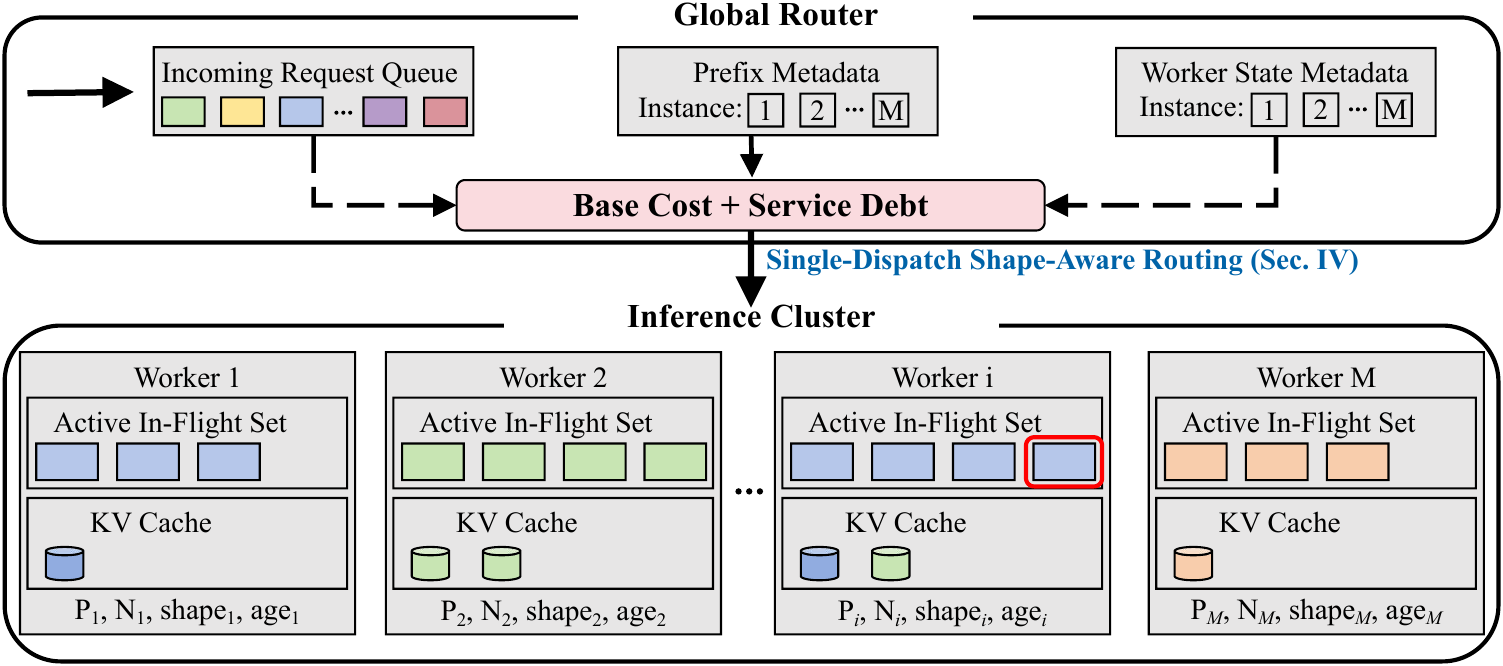}
    \vspace{-0.7cm}
    \caption{Architecture overview of \OurN across $M$ inference workers. For each incoming request, the global router combines an idle cache-dependent base cost from prefix metadata with a shape-aware service debt estimated from router-local worker-state metadata ($P_i, N_i, \mathrm{shape}_i, \mathrm{age}_i$), dispatching the request once to the selected destination (\eg Worker~$i$, red outline); outside calibrated concurrency bounds, the decision falls back to analytic token-pressure routing.}
    \label{fig:overview}
    \vspace{-0.4cm}
\end{figure*}

Guided by the empirical and analytical insights in Section~\ref{sec:background}, we design \OurN, an interference-aware global routing framework for prefix-cached distributed LLM inference services. As illustrated in Fig.~\ref{fig:overview}, \OurN operates over an inference cluster $\mathcal{W}=\{1,\dots,M\}$ and routes each arriving request in a single dispatch pass using router-local metadata. Section~\ref{sec:design_overview} formalizes the system architecture and event-driven in-flight lifecycle model; Section~\ref{subsec:decoupled_cost} presents the decoupled base-cost and service-debt formulation; Section~\ref{sec:shape_routing} details the \pressurethree state representation and debt predictor; and Section~\ref{sec:robust_routing} specifies the whole-decision OOD fallback policy and compositional integration with history-aware prefix schedulers.

\subsection{System Architecture and In-Flight Lifecycle Model}
\label{sec:design_overview}

\OurN sits on the request-dispatch path between clients and $M$ replicated LLM serving instances (\eg vLLM workers with paged KV caching and chunked prefill~\cite{kwon2023vllm}). To avoid engine coupling and GPU overhead, the global router does not query internal scheduler queues or issue speculative probe requests. Instead, it maintains two lightweight router-local metadata structures:
\begin{enumerate}
    \item \textit{Prefix metadata:} Tracks cached prompt prefixes across workers so that, for any incoming request $r$ with routing-prefix length $L_r$, the router can look up the matched reusable-prefix length $H_i(r) \in [0, L_r]$ on each candidate worker $i \in \mathcal{W}$.
    \item \textit{Worker-state metadata:} Maintains the active in-flight request set $\mathcal{A}_i(t)$ currently executing on each worker $i$, where active-set cardinality is $N_i(t) = \vert{}\mathcal{A}_i(t)\vert{}$.
\end{enumerate}

For each active request $q \in \mathcal{A}_i(t)$, the router stores a compact five-tuple entry:
\begin{equation}
    e_q = \bigl(\mathrm{id}_q,\, a_q,\, s_q,\, H_q,\, L_q\bigr),
    \label{eq:service_entry}
\end{equation}
where $\mathrm{id}_q$ is the unique request identifier, $a_q$ is the router dispatch timestamp, $L_q$ is the prompt prefix length, $H_q$ is the reusable-prefix length matched on the assigned worker at dispatch, and $s_q$ is the initial token service work charged upon dispatch:
\begin{equation}
    s_q = \max\bigl(1,\, L_q - H_q + O_q\bigr),
    \label{eq:service_work}
\end{equation}
with $O_q$ denoting the requested output-token budget (or a conservative configured default when an explicit budget is unspecified). Subtracting $H_q$ from $L_q$ accounts for prefill tokens bypassed via KV-cache reuse.

At any subsequent routing instant $t \ge a_q$, the router approximates the remaining token work of active request $q$ and its residence age $\alpha_q(t)$ as
\begin{equation}
    \hat{w}_q(t) = \max\bigl(0,\, s_q - \mu(t - a_q)\bigr),
    \qquad
    \alpha_q(t) = t - a_q,
    \label{eq:remaining_work}
\end{equation}
where $\mu > 0$ is a serving-configuration-specific token drain rate fitted during offline calibration (\eg $\mu = 10$~tokens/ms on Qwen3-8B and $\mu = 36$~tokens/ms on Qwen3-4B). Summing $\hat{w}_q(t)$ over $q \in \mathcal{A}_i(t)$ recovers the aggregate remaining-token pressure $P_i(t)$ in~\eqref{eq:pressure}.

Crucially, active-set membership $\mathcal{A}_i(t)$ is governed strictly by observed request lifecycle events rather than by the linear decay approximation in~\eqref{eq:remaining_work}:
\begin{itemize}
    \item \textit{Dispatch:} Immediately prior to forwarding request $q$ to selected worker $i^\star$, the router computes $s_q$ via~\eqref{eq:service_work} and inserts $e_q$ into $\mathcal{A}_{i^\star}(t)$ so subsequent arrivals immediately observe the newly assigned load.
    \item \textit{Completion:} As soon as worker $i^\star$ finishes generating the response, $e_q$ is removed from $\mathcal{A}_{i^\star}(t)$, ensuring zero lingering residual work after completion.
    \item \textit{Failure or cancellation:} If an in-flight request fails, times out, or aborts, the router purges $e_q$ from $\mathcal{A}_{i^\star}(t)$ before propagating the error upstream, preventing terminated requests from leaving persistent \emph{phantom debt}.
\end{itemize}

\subsection{Decoupled Base-Cost and Service-Debt Formulation}
\label{subsec:decoupled_cost}

When request $r$ arrives at time $t$, \OurN evaluates each candidate worker $i \in \mathcal{W}$ by separating the intrinsic locality cost of serving $r$ from the execution interference imposed by co-resident requests:
\begin{equation}
    \mathrm{Score}_i(r,t)
    =
    C_i^{\mathrm{base}}(r)
    +
    \widehat{D}_i(r,t),
    \label{eq:service_debt_score}
\end{equation}
where $C_i^{\mathrm{base}}(r)$ denotes the cache-dependent base latency of executing request $r$ on an otherwise idle worker, and $\widehat{D}_i(r,t)$ estimates the expected TTFT \emph{service debt} caused by worker $i$'s active set $\mathcal{A}_i(t)$.

Evaluating $C_i^{\mathrm{base}}(r)$ under an explicit idle condition is essential to avoid duplicated load accounting. Analytic token-pressure cost models typically predict TTFT as a load-coupled function $C_{\mathrm{TP}}(r, P_i(t))$ that already embeds a linear pressure penalty. Adding an estimated interference term onto $C_{\mathrm{TP}}(r, P_i(t))$ would count background workload twice. \OurN therefore strips the load contribution from the base model by evaluating
\begin{equation}
    C_i^{\mathrm{base}}(r)
    =
    \begin{cases}
        C_{\mathrm{hit}}(r, P=0), & \text{if reusable prefix cached on } i, \\
        C_{\mathrm{miss}}(r),     & \text{otherwise},
    \end{cases}
    \label{eq:base_cost}
\end{equation}
so that worker contention enters $\mathrm{Score}_i(r,t)$ solely through $\widehat{D}_i(r,t)$. This orthogonal decomposition also keeps the interference estimator modular: upgrading the prefix-matching structure or base prefill cost curve requires no modification to the worker-state representation.

A simple diagnostic extension beyond scalar pressure is an affine cardinality penalty,
\begin{equation}
    D_i^{(0)}(t) = \lambda \frac{P_i(t)}{\mu} + \beta N_i(t),
    \label{eq:fixed_debt_prototype}
\end{equation}
with fixed weights $(\lambda, \beta)$. While~\eqref{eq:fixed_debt_prototype} distinguishes single-request from multi-request states at equal pressure, a static linear penalty cannot capture the nonlinear, context-length-dependent interaction among batch width, short-tail request draining, and prefill/decode phase mixing under chunked prefill. \OurN therefore replaces~\eqref{eq:fixed_debt_prototype} with a structured active-set representation and a lightweight nonlinear regressor.

\subsection{\pressurethree State Representation and Debt Predictor}
\label{sec:shape_routing}

At routing time $t$, the active workload on worker $i$ forms an unordered, variable-length set of per-request state pairs:
\begin{equation}
    \mathcal{S}_i(t)
    =
    \bigl\{
        \mathbf{x}_q(t) = \bigl(\hat{w}_q(t),\, \alpha_q(t)\bigr)
        \;:\;
        q \in \mathcal{A}_i(t)
    \bigr\}.
    \label{eq:worker_set}
\end{equation}
Rather than passing variable-length sets through an online neural encoder~\cite{zaheer2017deepsets,lee2019settransformer} on every routing decision, \pressurethree maps $(L_r, \mathcal{S}_i(t))$ via a deterministic, permutation-invariant operator $\Phi(\cdot)$ into a fixed-dimensional vector $\mathbf{z}_i(r,t) \in \mathbb{R}^{51}$:
\begin{equation}
\begin{aligned}
    &\mathbf{z}_i(r,t) = \Phi\bigl(L_r, \mathcal{S}_i(t)\bigr) \\
    &\quad = \bigl[
        L_r, P_i(t), N_i(t),
        \boldsymbol{\phi}_{\mathrm{glob}},
        \boldsymbol{\phi}_{\mathrm{disp}},
        \boldsymbol{\phi}_{\mathrm{tail}},
        \boldsymbol{\phi}_{\mathrm{age}}
    \bigr].
\end{aligned}
\label{eq:shape_summary}
\end{equation}

Conditioning on $L_r$ allows the estimator to account for how long the incoming request remains exposed to co-resident batch contention, while $C_i^{\mathrm{base}}(r)$ independently captures cache-hit versus cache-miss base prefill cost.

\begin{table}[t]
\caption{\pressurethree Feature Groups and Dimensionality}
\label{tab:feature_groups}
\centering
\setlength{\tabcolsep}{2pt}
\begin{tabular*}{\columnwidth}{@{\extracolsep{\fill}}lcc@{}}
\toprule
{\scriptsize\textbf{Feature Group}} & {\scriptsize\textbf{Added}} & {\scriptsize\textbf{Cumulative}} \\
\midrule
Prefix context ($L_r$) + pressure ($P_i$) + cardinality ($N_i$) & $3$  & $3$  \\
Global and occupancy work statistics ($\boldsymbol{\phi}_{\mathrm{glob}}$) & $7$  & $10$ \\
Work-dispersion statistics ($\boldsymbol{\phi}_{\mathrm{disp}}$)           & $2$  & $12$ \\
Ranked and tail work statistics ($\boldsymbol{\phi}_{\mathrm{tail}}$)      & $25$ & $37$ \\
Request-age statistics ($\boldsymbol{\phi}_{\mathrm{age}}$)                & $14$ & $51$ \\
\bottomrule
\end{tabular*}
\end{table}

Table~\ref{tab:feature_groups} summarizes the five progressive feature groups in \pressurethree:
\begin{enumerate}
    \item \textit{Context, pressure, and cardinality ($3$ fields):} Incoming prefix length $L_r$, aggregate remaining tokens $P_i(t)$, and active count $N_i(t)$, recording prompt scale, total area under the remaining-work trajectory, and initial batch width.
    \item \textit{Global and occupancy work statistics ($7$ fields):} Coarse scale summaries of $\{\hat{w}_q(t)\}$, including mean, extrema, and occupancy ratios relative to batch token budgets.
    \item \textit{Work-dispersion statistics ($2$ fields):} Standard deviation and distributional spread of remaining work across active requests, separating uniform allocations from skewed ones.
    \item \textit{Ranked and tail work statistics ($25$ fields):} Constructed by sorting $\{\hat{w}_q(t)\}_{q \in \mathcal{A}_i(t)}$ in descending order (with zero-padding when $N_i(t)$ is smaller than the slot count) to extract top-$k$ heavy-request slots and tail quantiles. Value sorting without request identifiers ensures exact \emph{permutation invariance}---permuting storage order in $\mathcal{A}_i(t)$ leaves $\mathbf{z}_i(r,t)$ unchanged---while preserving completion-tail structure.
    \item \textit{Request-age statistics ($14$ fields):} Moments, extrema, and ranked quantiles of residence times $\{\alpha_q(t)\}_{q \in \mathcal{A}_i(t)}$, providing a lightweight proxy for execution phase (\eg newly dispatched requests still consuming compute-heavy prefill chunks versus mature decode requests).
\end{enumerate}
Controlled offline benchmark labels (\eg synthetic shape family or phase tags) are excluded from $\mathbf{z}_i(r,t)$. Moreover, \pressurethree is treated as a uniform expressive interface rather than a universally minimal sufficient statistic; Section~\ref{sec:evaluation} evaluates these groups progressively to quantify their configuration-dependent marginal gains.

To map $\mathbf{z}_i(r,t)$ to service debt on the CPU routing path, \OurN employs a compact histogram-based gradient-boosted (HGB) regression tree ensemble $g_\theta$:
\begin{equation}
    \widehat{D}_i(r,t)
    =
    g_\theta\bigl(\mathbf{z}_i(r,t)\bigr).
    \label{eq:debt_predictor}
\end{equation}
Parameters $(\mu, \theta)$ are calibrated offline per serving configuration via controlled probe measurements. During calibration, a target worker is warmed with reusable prefixes and loaded with background requests spanning diverse active counts ($N \le N_{\mathrm{cal}}$), pressures, work shapes, and execution ages. A pre-armed probe request inside the router triggers once decision-time $(N, P)$ enters the target window, recording ground-truth TTFT interference without engine instrumentation. Tree-ensemble inference runs in a few milliseconds on a single CPU thread (and supports batched evaluation across candidate workers), requiring only $\approx 1.76$~MiB of serialized model state.

\subsection{Online Fallback Policy and Scheduler Composition}
\label{sec:robust_routing}

\begin{algorithm}[t]
\caption[Guardrailed Single-Dispatch Routing in \OurN]{{\fontsize{9pt}{9pt}\selectfont Guardrailed Single-Dispatch Routing in \OurN}}
\label{alg:routing}
\begin{algorithmic}[1]
\Statex \textbf{Input:} Arriving request $r$ (prefix length $L_r$, budget $O_r$) at time $t$; candidate set $\mathcal{C}(r) \subseteq \mathcal{W}$; calibrated bound $N_{\mathrm{cal}}$.
\Statex \textbf{Output:} Selected destination worker $i^\star \in \mathcal{C}(r)$.
\For{each worker $i \in \mathcal{C}(r)$}
    \State Lookup matched prefix $H_i(r)$ and active count $N_i(t) = \vert{}\mathcal{A}_i(t)\vert{}$
    \State Update $\hat{w}_q(t), \alpha_q(t)$ for $q \in \mathcal{A}_i(t)$ via~\eqref{eq:remaining_work}; sum $P_i(t)$
\EndFor
\State $N_{\max}(t) \gets \max_{i \in \mathcal{C}(r)} N_i(t)$
\If{$N_{\max}(t) \le N_{\mathrm{cal}}$} \Comment{In-support shape-aware mode}
    \For{each worker $i \in \mathcal{C}(r)$}
        \State Build $51$-D state $\mathbf{z}_i(r,t) \gets \Phi(L_r, \mathcal{S}_i(t))$ via~\eqref{eq:shape_summary}
        \State $S_i(r,t) \gets C_i^{\mathrm{base}}(r) + g_\theta(\mathbf{z}_i(r,t))$
    \EndFor
\Else \Comment{Whole-decision OOD fallback}
    \For{each worker $i \in \mathcal{C}(r)$}
        \State $S_i(r,t) \gets C_i^{\mathrm{TP}}(r, P_i(t))$
    \EndFor
\EndIf
\State Select $i^\star \gets \arg\min_{i \in \mathcal{C}(r)} S_i(r,t)$ with deterministic tie-breaking
\State Charge $s_r \gets \max(1, L_r - H_{i^\star}(r) + O_r)$ and insert $e_r$ into $\mathcal{A}_{i^\star}(t)$
\State Dispatch $r$ once to worker $i^\star$ (\textbf{on finish/error:} purge $e_r$ from $\mathcal{A}_{i^\star}$)
\State \Return $i^\star$
\end{algorithmic}
\end{algorithm}

\subsubsection{Whole-Decision OOD Fallback Guard}
Because routing decisions alter subsequent worker states in a closed loop, heavy traffic bursts can push worker concurrency beyond the maximum calibrated support $N_{\mathrm{cal}}$ ($N_{\mathrm{cal}}=32$ in our implementation). Extrapolating tree or neural regressors outside $N_{\mathrm{cal}}$ risks misranking congested workers and amplifying queue backlogs: tree ensembles clamp predictions to boundary leaf values once concurrency exceeds training support---underestimating marginal queueing delay on overloaded instances---whereas unconstrained continuous regressors can extrapolate erratically.

Let $N_{\max}(t) = \max_{i \in \mathcal{C}(r)} N_i(t)$ denote the maximum active concurrency across the candidate worker set $\mathcal{C}(r) \subseteq \mathcal{W}$ evaluated for request $r$ ($\mathcal{C}(r)=\mathcal{W}$ in standalone \OurN). As outlined in Algorithm~\ref{alg:routing} (lines~5--15), \OurN enforces a decision-wide support check before invoking the regressor:
\begin{equation}
    S_i(r,t)
    =
    \begin{cases}
        C_i^{\mathrm{base}}(r) + g_\theta\bigl(\mathbf{z}_i(r,t)\bigr), & \text{if } N_{\max}(t) \le N_{\mathrm{cal}}, \\
        C_i^{\mathrm{TP}}\bigl(r, P_i(t)\bigr),                       & \text{if } N_{\max}(t) > N_{\mathrm{cal}},
    \end{cases}
    \label{eq:ood_guard}
\end{equation}
where $C_i^{\mathrm{TP}}\bigl(r, P_i(t)\bigr)$ denotes worker $i$'s analytic load-coupled token-pressure TTFT estimate from Section~IV-B.

Crucially,~\eqref{eq:ood_guard} switches the \emph{entire routing decision} whenever any candidate exceeds $N_{\mathrm{cal}}$, rather than applying an analytic fallback or static penalty solely to individual out-of-range workers. Penalizing only out-of-support workers compares analytic scores on congested candidates against learned scores on in-range candidates across incompatible calibration scales, which can prematurely divert requests away from prefix-warm workers near $N_{\mathrm{cal}}$. Evaluating all candidates within a single consistent score space preserves accurate shape-aware ranking inside the calibrated regime while degrading deterministically---and bypassing $51$-D feature construction and tree inference---under heavy overload.

\subsubsection{Single-Dispatch Selection and Deterministic Tie-Breaking}
Given candidate scores $\{S_i(r,t)\}_{i \in \mathcal{C}(r)}$, the router selects a single destination worker in one pass without speculative probing copies:
\begin{equation}
    i^\star = \arg\min_{i \in \mathcal{C}(r)} S_i(r,t).
    \label{eq:final_routing}
\end{equation}
When multiple candidates achieve identical minimum scores, ties are broken deterministically in strict lexicographic order: (i) larger matched reusable-prefix length $H_i(r)$, (ii) smaller active concurrency $N_i(t)$, and (iii) smaller worker index $i$. Deterministic tie-breaking eliminates router-induced variance across repeated runs while favoring KV-cache locality on exact cost ties. Immediately before network forwarding, the router charges initial token work $s_r$ and inserts $e_r$ into $\mathcal{A}_{i^\star}(t)$ (lines~17--18 of Algorithm~\ref{alg:routing}) so subsequent arrivals observe the updated state without engine polling delay.

\subsubsection{Compositional Integration with History-Aware Prefix Schedulers}
Standalone \OurN optimizes short-horizon pre-first-token interference over the arriving request's execution window, whereas history-aware prefix schedulers such as Preble~\cite{srivatsa2025preble} regulate multi-request prefix placement and cumulative load balance over longer horizons. On smaller, fast-draining models where idle prefill savings and transient queueing delays have comparable magnitudes, myopically chasing small instantaneous debt differences can steer traffic away from prefix-warm instances and erode long-term KV-cache hit ratios.

Because $\widehat{D}_i(r,t)$ relies purely on router-local lifecycle events, \OurN integrates cleanly as a composable execution-state module inside history-aware routers. In our composed policy (\emph{Preble-E2+\OurN}), the router retains Preble's global prompt-tree exploit/explore candidate selection $\mathcal{C}_{\mathrm{Preble}}(r) \subseteq \mathcal{W}$ and its sliding $180$-s historical demand accounting, while replacing Preble's coarse scalar instantaneous load heuristic with the guardrailed \OurN score $S_i(r,t)$ in~\eqref{eq:ood_guard}. Overall, this design maintains single-dispatch execution, non-duplicated idle base-cost accounting, exact permutation invariance, immediate lifecycle updates without phantom debt, and support-bounded closed-loop robustness.

\section{Experiment and Result Analysis}
\label{sec:evaluation}

We evaluate \OurN across offline controlled benchmarks and closed-loop distributed vLLM deployments to answer four research questions:
\begin{itemize}
    \item \textbf{RQ1 (Offline Estimation Accuracy):} How accurately does \pressurethree estimate pre-first-token interference compared with scalar token pressure, partial feature subsets, and neural set encoders?
    \item \textbf{RQ2 (Closed-Loop Latency and SLO Attainment):} Does \OurN reduce tail TTFT and end-to-end (E2E) latency against heuristic and prefix-aware routers, and how effectively does it compose with Preble-E2?
    \item \textbf{RQ3 (Cluster Scalability and Model Generalization):} Do the contention-regime gains generalize from two to four GPU workers and across model scales (Qwen3-8B and recalibrated Qwen3-4B)?
    \item \textbf{RQ4 (OOD Guard Robustness and Routing Overhead):} How essential is the whole-decision OOD fallback near saturation, and what are the CPU latency, memory, and calibration costs?
\end{itemize}

\subsection{Experimental Setup}
\label{subsec:exp_setup}

\subsubsection{Hardware and Serving Configuration}
We implement \OurN as an engine-external CPU global router over vLLM~\cite{kwon2023vllm} (v0.27.1, PyTorch~2.13.0, CUDA~13.2) on an Ubuntu~22.04.3 server equipped with dual Intel Xeon Platinum 8380 CPUs, $1.0$~TiB RAM, and eight NVLink-connected NVIDIA A100-SXM4-80GB GPUs. Each worker runs as an independent single-GPU vLLM instance (\texttt{TP=1, PP=1}) using \texttt{bfloat16} precision, a $16{,}384$-token maximum context length, \texttt{gpu-memory-utilization=0.85}, prefix caching, chunked prefill, and \texttt{max-num-batched-tokens=4096}. To measure single-core routing overhead conservatively, OpenMP, MKL, OpenBLAS, and NumExpr are pinned to a single CPU thread. Our primary cluster deploys two GPU workers serving Qwen3-8B; we further evaluate a four-worker Qwen3-8B cluster and an independently calibrated two-worker Qwen3-4B cluster.

\subsubsection{Offline Calibration and Closed-Loop Workloads}
For Qwen3-8B ($\mu = 10$~tokens/ms, $N_{\mathrm{cal}}=32$), we collect $1{,}920$ controlled probe states split into $1{,}355$ training, $180$ validation, and $385$ held-out test probes spanning $77$ distinct background scenarios. For Qwen3-4B, we execute the entire calibration pipeline from scratch without transferring Qwen3-8B parameters, obtaining $\mu = 36$~tokens/ms and a separate $1{,}920$-state dataset under the same $51$-D \pressurethree schema.

For closed-loop serving, the two-worker Qwen3-8B benchmark dispatches $300$ requests across $16$ prefix-sharing sessions at offered arrival rates of $2, 4, 6, 7,$ and $8$~requests/s. The four-worker Qwen3-8B benchmark scales proportionally to $600$ requests across $32$ sessions at $8, 12, 14,$ and $16$~requests/s, and the two-worker Qwen3-4B benchmark evaluates $300$ requests across $16$ sessions at $4, 8,$ and $12$~requests/s. Each policy--rate pair is repeated five times under identical arrival traces after resetting and equally warming worker KV caches via round-robin session initialization.

\subsubsection{Baselines and Metrics}
We compare standalone \OurN and \emph{Preble-E2+\OurN} against six baselines on the same vLLM backend:
\begin{enumerate}
    \item \textit{Round Robin:} Assigns requests cyclically across workers without locality or load awareness.
    \item \textit{Least Load:} Routes to the worker with minimum active request count $N_i(t)$, ignoring prefix reuse and remaining token budgets.
    \item \textit{Prefix First:} Greedily selects the worker offering the longest matched prefix $H_i(r)$.
    \item \textit{Token Pressure:} Analytic prefix- and load-aware routing combining idle cache-hit/miss cost with scalar remaining-token pressure $P_i(t)$.
    \item \textit{DualMap-SLO:} Implements DualMap's dual prompt-hashed candidate selection and SLO-aware load switch~\cite{yuan2026dualmap}. Because DualMap's default $5$-s TTFT threshold ($25{,}000$ tokens) never triggers load switching on our A100 testbed ($0/1{,}800$ dispatches at $6$--$8$~requests/s), we calibrate a tighter $1$-s threshold ($5{,}000$ tokens, \emph{DualMap-SLO-1s}) that actively balances load while maintaining $99.64\%$ prefix-token reuse at $8$~requests/s.
    \item \textit{Preble-E2:} Implements Preble's global prompt-tree exploit/explore scheduler with a $180$-s sliding historical demand window~\cite{srivatsa2025preble}.
\end{enumerate}

Offline accuracy is evaluated via held-out scenario-grouped MAE, root-mean-square error (RMSE), and Spearman rank correlation. Online performance is measured via five-run means of mean/p95/p99 TTFT, p95 E2E latency, achieved throughput, prefix-token hit ratio, peak active concurrency, TTFT-SLO attainment, and SLO goodput (completed requests/s satisfying the TTFT target). Complete per-rate numeric tables, DualMap threshold sensitivity counts, and auxiliary feature-group diagnostics are provided in the Supplementary Material.

\subsection{Offline Interference-Estimation Accuracy (RQ1)}
\label{subsec:eval_offline}

\begin{figure*}[t]
    \centering
    \includegraphics[width=\textwidth]{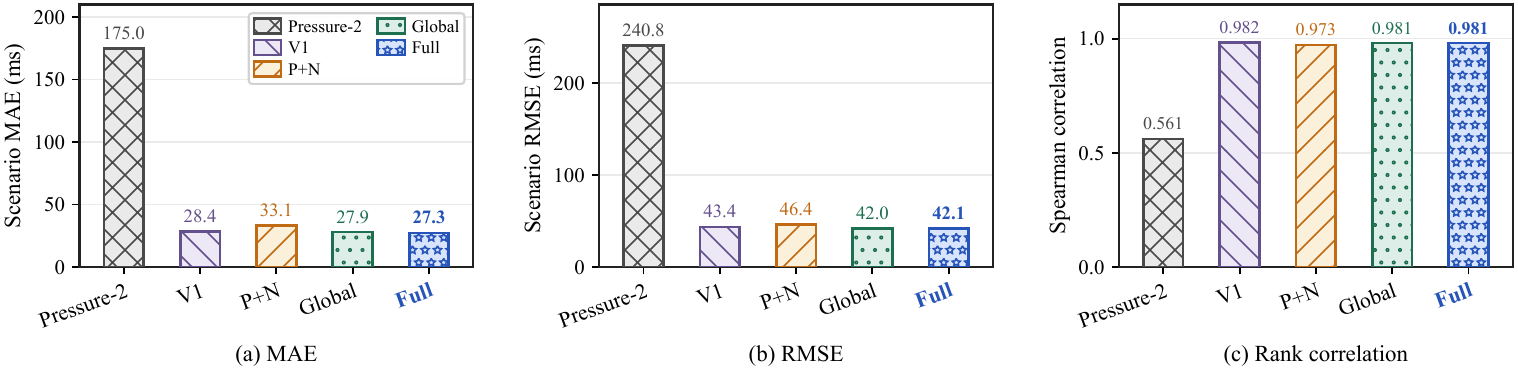}
    \vspace{-0.7cm}
    \caption{Held-out worker-state representation comparison on Qwen3-8B ($385$ test probes across $77$ scenarios). Adding active concurrency $N$ to aggregate pressure $P$ eliminates most of scalar token pressure's aliasing error, while global occupancy, work-shape, and request-age features yield further error reductions.}
    \label{fig:representation_ablation}
    \vspace{-0.4cm}
\end{figure*}

\begin{table}[t]
\caption{Held-Out Scenario Interference-Estimation Accuracy (77 Scenarios, 385 Test Probes per Model)}
\label{tab:offline_representations}
\centering
\footnotesize
\setlength{\tabcolsep}{2pt}
\begin{tabular*}{\columnwidth}{@{\extracolsep{\fill}}lccc@{}}
\toprule
{\scriptsize\textbf{Representation}} & {\scriptsize\textbf{MAE (ms)}} & {\scriptsize\textbf{RMSE (ms)}} & {\scriptsize\textbf{Spearman}} \\
\midrule
\multicolumn{4}{@{}l}{\textit{Qwen3-8B ($\mu = 10$~tokens/ms)}} \\
\quad Scalar Token Pressure (\pressuretwo) & $175.0$ & $240.8$ & $0.561$ \\
\quad Early shape prototype (V1)           & $28.4$  & $43.4$  & $\mathbf{0.982}$ \\
\quad $P + N$ ($3$-D)                      & $33.1$  & $46.4$  & $0.973$ \\
\quad $+\,$Global ($10$-D)                 & $27.9$  & $\mathbf{42.0}$ & $0.981$ \\
\quad Full \pressurethree ($51$-D)         & $\mathbf{27.3}$ & $42.1$ & $0.981$ \\
\midrule
\multicolumn{4}{@{}l}{\textit{Qwen3-4B ($\mu = 36$~tokens/ms, independently recalibrated)}} \\
\quad Scalar Token Pressure (\pressuretwo) & $148.4$ & $197.2$ & $0.393$ \\
\quad $P$ only ($2$-D)                     & $118.9$ & $133.4$ & $0.574$ \\
\quad $P + N$ ($3$-D)                      & $\mathbf{17.9}$ & $25.4$ & $\mathbf{0.979}$ \\
\quad $+\,$Global ($10$-D)                 & $20.4$  & $27.2$  & $0.971$ \\
\quad $+\,$Disp.+Tail ($37$-D)             & $18.1$  & $\mathbf{25.0}$ & $0.975$ \\
\quad Full \pressurethree ($51$-D)         & $18.4$  & $25.6$  & $0.978$ \\
\bottomrule
\end{tabular*}
\vspace{-0.5cm}
\end{table}

Fig.~\ref{fig:representation_ablation} and Table~\ref{tab:offline_representations} report held-out estimation fidelity across progressive feature subsets. On Qwen3-8B, scalar token pressure incurs $175.0$~ms scenario MAE and $0.561$ Spearman correlation due to load-state aliasing across different batch widths. Exposing cardinality $N$ alongside pressure $P$ ($3$-D) cuts scenario MAE by $81.1\%$ to $33.1$~ms ($0.973$ Spearman). Adding global occupancy ratios ($10$-D) lowers MAE to $27.9$~ms, and the full $51$-D \pressurethree representation (incorporating dispersion, sorted tail slots, and residence age) achieves the best accuracy at $27.3$~ms MAE ($0.981$ Spearman).

On independently recalibrated Qwen3-4B (bottom of Table~\ref{tab:offline_representations}), full \pressurethree similarly reduces scalar token-pressure MAE by $87.6\%$ from $148.4$ to $18.4$~ms ($0.978$ vs.\ $0.393$ Spearman). Notably, $P+N$ ($3$-D) already attains $17.9$~ms MAE on Qwen3-4B, with finer dispersion and age groups performing comparably offline. Two diagnostic experiments explain this regime boundary:
\begin{enumerate}
    \item \textit{Comparison with Deep Sets neural encoder ($N \le 8$):} On a $960$-state Qwen3-4B subset ($695/85/180$ train/validation/test probes across $36$ test scenarios) retaining raw per-request $(\hat{w}_q, \alpha_q)$ pairs, a permutation-invariant Deep Sets regressor~\cite{zaheer2017deepsets} ($2 \to 32 \to 32$ request MLP, masked mean pooling concatenated with $[L_r, P, N]$, and $35 \to 64 \to 32 \to 1$ readout across five seeds) achieves $16.49 \pm 0.88$~ms MAE---far outperforming scalar $P$ ($81.93$~ms), yet offering no advantage over $P+N$ ($14.03$~ms) or full \pressurethree ($15.01$~ms) with HGB trees. Thus, structured set summary features rather than neural encoder depth govern accuracy.
    \item \textit{Controlled fixed-$(P, N)$ persistence regime:} Holding $N=4$ and $P=3{,}200$~tokens fixed on Qwen3-4B across balanced ($\{1000,1000,1000,1000\}$), moderately skewed ($\{1600,800,800,800\}$), and heavily skewed ($\{2200,600,600,600\}$) decode states ($20$ paired rounds, $60$ probes), mean probe TTFT differs by at most $1.78$~ms ($30.15$, $28.59$, and $30.37$~ms; Friedman $p=0.212$). Consistent with the long-horizon persistence regime in Proposition~1, Qwen3-4B completes the probe's brief prefill ($\approx 30$~ms) long before the shortest active request drains ($\min_j r_j \gg H$), keeping active batch width constant at $N=4$ throughout prefill.
\end{enumerate}

\subsection{Closed-Loop Latency and SLO Attainment (RQ2)}
\label{subsec:eval_online}

\begin{figure*}[t]
    \centering
    \includegraphics[width=\textwidth]{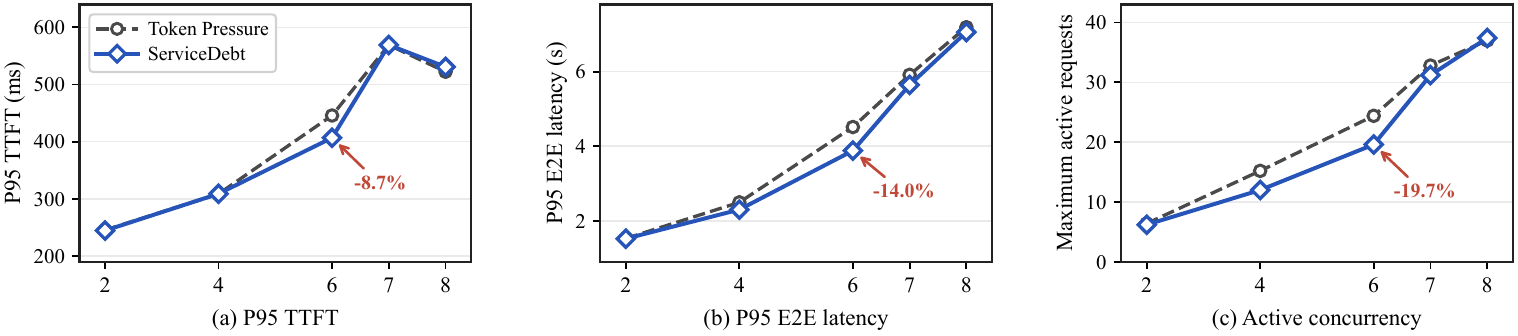}
    \vspace{-0.7cm}
    \caption{Closed-loop serving performance across offered arrival rates on two Qwen3-8B workers (five-run means). \OurN lowers tail TTFT, p95 E2E latency, and peak concurrency across the contention regime ($4$--$7$~requests/s) and falls back cleanly to Token Pressure at $8$~requests/s.}
    \label{fig:online_main}
    \vspace{-0.2cm}
\end{figure*}

\begin{table}[t]
\caption{Closed-Loop Comparison With Heuristic Routers on Two Qwen3-8B Workers at 6 Requests/s (Five-Run Means)}
\label{tab:canonical_baselines}
\centering
\footnotesize
\setlength{\tabcolsep}{2pt}
\begin{tabular*}{\columnwidth}{@{\extracolsep{\fill}}lcccc@{}}
\toprule
{\scriptsize\textbf{Policy}} & {\scriptsize\textbf{P95 TTFT (ms)}} & {\scriptsize\textbf{P99 TTFT (ms)}} & {\scriptsize\textbf{P95 E2E (ms)}} & {\scriptsize\textbf{Max Active}} \\
\midrule
Round Robin    & $618.6$ & $952.2$ & $4{,}293.4$ & $18.8$ \\
Least Load     & $649.7$ & $957.5$ & $3{,}985.2$ & $\mathbf{16.4}$ \\
Prefix First   & $492.5$ & $723.8$ & $5{,}178.4$ & $28.4$ \\
Token Pressure & $445.9$ & $642.1$ & $4{,}514.4$ & $24.4$ \\
\textbf{\OurN} & $\mathbf{406.9}$ & $\mathbf{586.9}$ & $\mathbf{3{,}880.5}$ & $19.6$ \\
\bottomrule
\end{tabular*}
\vspace{-0.5cm}
\end{table}

\subsubsection{Offered-Load Sweep and Heuristic Baselines}
Fig.~\ref{fig:online_main} evaluates \OurN against Token Pressure across $2$--$8$~requests/s on two Qwen3-8B workers (on a $20$-state forced-dispatch sanity check, both policies match the empirical oracle on $95\%$ of states with $2.15$~ms mean regret). At $2$~requests/s, worker contention is negligible and both routers perform nearly identically ($244.6$ vs.\ $245.5$~ms p95 TTFT). Once concurrent batches form at $4$~requests/s, \OurN lowers p95 E2E latency by $7.8\%$ ($2{,}300.7$ vs.\ $2{,}494.7$~ms). Under heavy contention at $6$~requests/s, \OurN reduces mean TTFT by $3.8\%$ ($210.4$ vs.\ $218.8$~ms), p95 TTFT by $8.7\%$ ($406.9$ vs.\ $445.9$~ms), p99 TTFT by $8.6\%$ ($586.9$ vs.\ $642.1$~ms), p95 E2E latency by $14.0\%$ ($3{,}880.5$ vs.\ $4{,}514.4$~ms), and peak active concurrency by $19.7\%$ ($19.6$ vs.\ $24.4$), while sustaining matched throughput ($5.910$ vs.\ $5.903$~requests/s) and $99.33\%$ prefix-token reuse. At $7$~requests/s, \OurN retains a $4.6\%$ p95 E2E latency advantage before deterministically converging to Token Pressure at $8$~requests/s when concurrency crosses $N_{\mathrm{cal}}=32$.

As shown in Table~\ref{tab:canonical_baselines} at $6$~requests/s, Round Robin and Least Load bound active concurrency ($18.8$ and $16.4$) but trigger frequent prefix misses, pushing p95 TTFT above $618$~ms. Prefix First preserves cache hits but concentrates traffic onto hot instances ($28.4$ peak active requests, $5{,}178.4$~ms p95 E2E). \OurN lowers p95 TTFT by $34.2\%$, $37.4\%$, and $17.4\%$ over Round Robin, Least Load, and Prefix First, respectively, while cutting p95 E2E latency by $25.1\%$ relative to Prefix First.

\begin{figure*}[t]
    \centering
    \includegraphics[width=\textwidth]{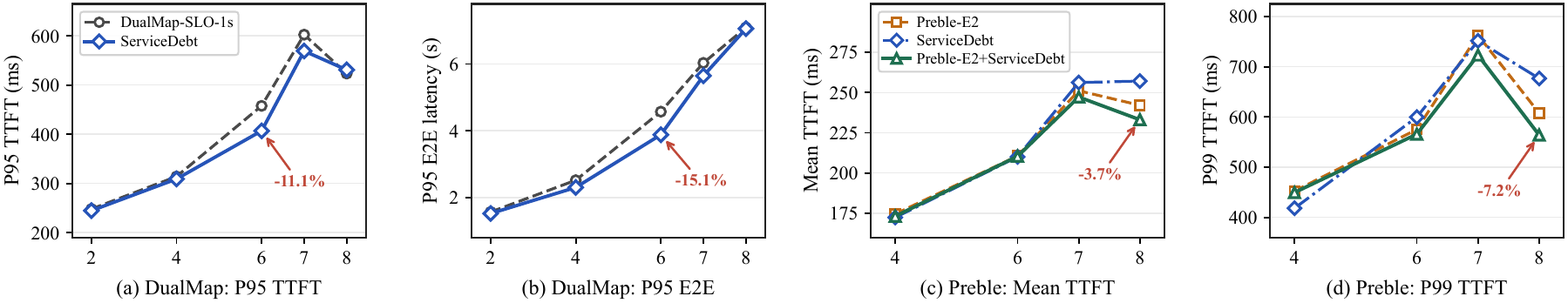}
    \vspace{-0.7cm}
    \caption{Closed-loop comparison against prefix-aware routers (DualMap-SLO-1s and Preble-E2) and compositional integration (Preble-E2+\OurN) across offered arrival rates (req/s) on two Qwen3-8B workers (five-run means).}
    \label{fig:scheduler_comparison}
    \vspace{-0.2cm}
\end{figure*}

\begin{figure*}[t]
    \centering
    \includegraphics[width=\textwidth]{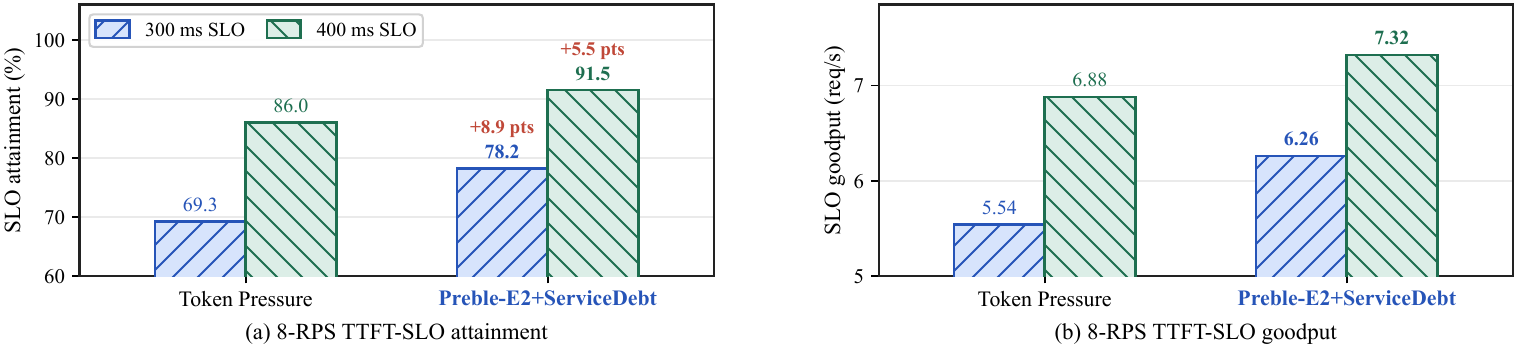}
    \vspace{-0.7cm}
    \caption{TTFT-SLO attainment and SLO goodput on two Qwen3-8B workers at $8$~offered requests/s under $300$-ms and $400$-ms TTFT targets.}
    \label{fig:slo_goodput}
    \vspace{-0.4cm}
\end{figure*}

\subsubsection{Prefix-Aware Routers, Composition, and SLO Goodput}
Fig.~\ref{fig:scheduler_comparison} compares \OurN with DualMap-SLO-1s and Preble-E2. At $6$~requests/s, standalone \OurN reduces p95 TTFT by $11.1\%$ ($406.9$ vs.\ $457.7$~ms) and p95 E2E latency by $15.1\%$ ($3{,}880.5$ vs.\ $4{,}570.9$~ms) relative to DualMap-SLO-1s. Against Preble-E2, standalone \OurN delivers lower p95/p99 TTFT at $4$~requests/s ($308.2/418.2$~ms vs.\ $333.7/452.5$~ms), whereas Preble-E2's $180$-s historical load window restrains cumulative queue buildup more effectively near saturation ($5{,}799.2$ vs.\ $7{,}655.5$~ms p95 E2E at $8$~requests/s).

Composing \OurN inside Preble-E2 (\emph{Preble-E2+\OurN}) unites long-horizon demand balancing with shape-aware instantaneous debt: at $8$~requests/s, it cuts Preble-E2's mean TTFT by $3.7\%$ ($233.1$ vs.\ $242.1$~ms), p95 TTFT by $3.7\%$ ($439.9$ vs.\ $456.8$~ms), and p99 TTFT by $7.2\%$ ($563.9$ vs.\ $607.6$~ms) while maintaining $8.047$~requests/s throughput and $99.2\%$ prefix-token hit ratio. Fig.~\ref{fig:slo_goodput} demonstrates the resulting service-level impact at $8$~requests/s: under a $300$-ms TTFT SLO, \emph{Preble-E2+\OurN} lifts attainment from $69.3\%$ (Token Pressure) to $78.2\%$ ($+8.9$~percentage points, raising SLO goodput from $5.54$ to $6.26$~requests/s), and under a $400$-ms TTFT SLO from $86.0\%$ to $91.5\%$ ($6.88$ to $7.32$~requests/s goodput).

\subsection{Cluster Scalability and Model Generalization (RQ3)}
\label{subsec:eval_scalability}

\begin{figure*}[t]
    \centering
    \includegraphics[width=\textwidth]{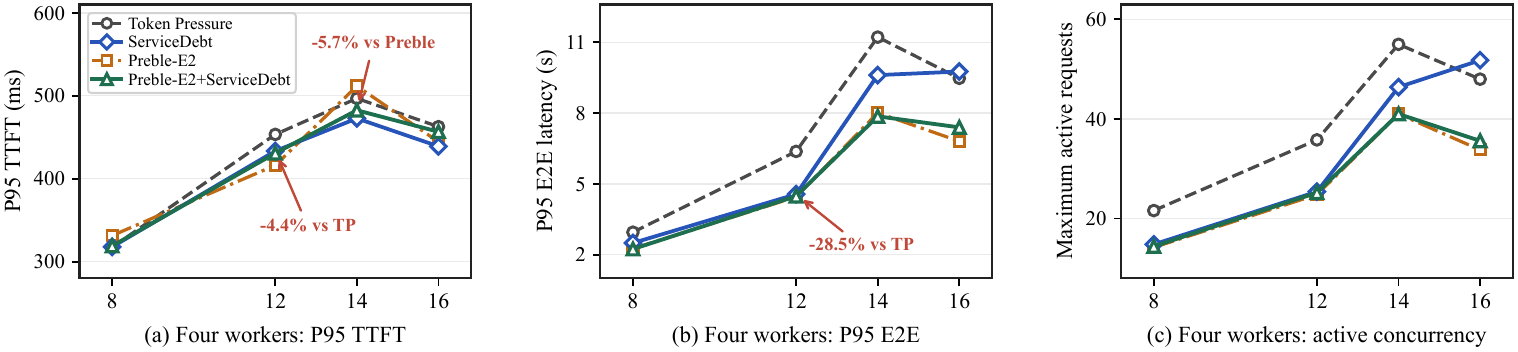}
    \vspace{-0.7cm}
    \caption{Four-worker Qwen3-8B scalability across $8$--$16$~requests/s ($600$ requests across $32$ prefix-sharing sessions, five-run means).}
    \label{fig:four_worker_scaling}
    \vspace{-0.2cm}
\end{figure*}

\begin{table*}[t]
\caption{Four-Worker Qwen3-8B Scalability and Two-Worker Qwen3-4B Generalization Results (Five-Run Means)}
\label{tab:scaling_generalization}
\centering
\setlength{\tabcolsep}{2pt}
\begin{tabular*}{\textwidth}{@{\extracolsep{\fill}}lclccccccc@{}}
\toprule
{\scriptsize\textbf{Deployment}} & {\scriptsize\textbf{RPS}} & {\scriptsize\textbf{Policy}} & {\scriptsize\textbf{Mean TTFT (ms)}} & {\scriptsize\textbf{P95 TTFT (ms)}} & {\scriptsize\textbf{P99 TTFT (ms)}} & {\scriptsize\textbf{P95 E2E (ms)}} & {\scriptsize\textbf{Ach. RPS}} & {\scriptsize\textbf{Prefix-Hit}} & {\scriptsize\textbf{Max Active}} \\
\midrule
\multirow{8}{*}{\shortstack[l]{Qwen3-8B\\(4 Workers)}}
 & \multirow{4}{*}{$12$}
   & Token Pressure    & $212.2$ & $453.4$ & $620.0$ & $6{,}374.1$ & $11.589$ & $\mathbf{0.994}$ & $35.8$ \\
 & & \OurN             & $204.6$ & $433.4$ & $597.9$ & $4{,}560.1$ & $11.845$ & $0.987$ & $25.4$ \\
 & & Preble-E2         & $203.1$ & $\mathbf{416.2}$ & $\mathbf{562.0}$ & $\mathbf{4{,}448.6}$ & $\mathbf{11.903}$ & $0.990$ & $\mathbf{24.8}$ \\
 & & Preble-E2+\OurN   & $\mathbf{201.9}$ & $430.8$ & $569.3$ & $4{,}479.9$ & $11.900$ & $0.987$ & $25.2$ \\
\cmidrule{2-10}
 & \multirow{4}{*}{$14$}
   & Token Pressure    & $232.0$ & $496.8$ & $691.6$ & $11{,}217.9$ & $11.728$ & $\mathbf{0.995}$ & $55.0$ \\
 & & \OurN             & $\mathbf{229.5}$ & $\mathbf{472.7}$ & $\mathbf{664.8}$ & $9{,}608.7$ & $12.083$ & $0.987$ & $46.4$ \\
 & & Preble-E2         & $235.8$ & $511.7$ & $715.3$ & $8{,}009.2$ & $12.464$ & $0.992$ & $\mathbf{41.0}$ \\
 & & Preble-E2+\OurN   & $231.4$ & $482.5$ & $720.4$ & $\mathbf{7{,}861.2}$ & $\mathbf{12.476}$ & $0.988$ & $\mathbf{41.0}$ \\
\midrule
\multirow{8}{*}{\shortstack[l]{Qwen3-4B\\(2 Workers)}}
 & \multirow{4}{*}{$4$}
   & Token Pressure    & $\mathbf{111.3}$ & $193.1$ & $266.5$ & $1{,}418.5$ & $4.221$ & $\mathbf{0.995}$ & $10.6$ \\
 & & \OurN             & $111.4$ & $\mathbf{187.8}$ & $\mathbf{252.1}$ & $\mathbf{1{,}248.9}$ & $\mathbf{4.225}$ & $0.986$ & $\mathbf{7.6}$ \\
 & & Preble-E2         & $111.7$ & $195.3$ & $263.8$ & $1{,}289.7$ & $4.222$ & $0.994$ & $8.8$ \\
 & & Preble-E2+\OurN   & $111.4$ & $196.5$ & $259.7$ & $1{,}288.2$ & $4.223$ & $0.990$ & $8.8$ \\
\cmidrule{2-10}
 & \multirow{4}{*}{$8$}
   & Token Pressure    & $136.5$ & $267.2$ & $346.1$ & $2{,}913.4$ & $8.329$ & $0.994$ & $22.6$ \\
 & & \OurN             & $160.0$ & $356.8$ & $603.3$ & $3{,}436.2$ & $8.336$ & $0.947$ & $23.6$ \\
 & & Preble-E2         & $136.6$ & $261.3$ & $\mathbf{319.1}$ & $2{,}240.1$ & $8.331$ & $\mathbf{0.995}$ & $\mathbf{16.4}$ \\
 & & Preble-E2+\OurN   & $\mathbf{133.7}$ & $\mathbf{253.7}$ & $352.9$ & $\mathbf{2{,}187.5}$ & $\mathbf{8.337}$ & $0.991$ & $17.0$ \\
\bottomrule
\end{tabular*}
\vspace{-0.2cm}
\end{table*}

\begin{figure*}[t]
    \centering
    \includegraphics[width=\textwidth]{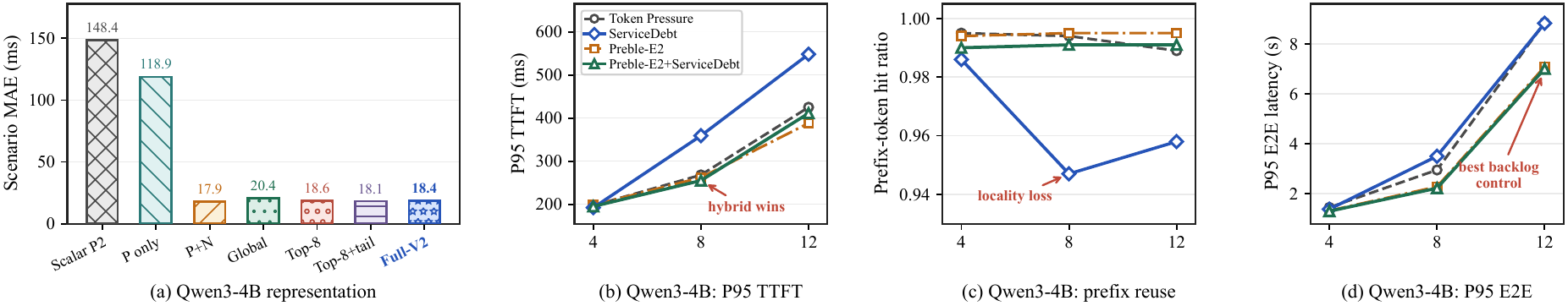}
    \vspace{-0.7cm}
    \caption{Cross-model generalization on independently recalibrated Qwen3-4B ($\mu = 36$~tokens/ms). (a) Structured representations sharply reduce held-out MAE. (b)--(d) Across offered arrival rates (4--12~req/s), standalone instantaneous routing experiences locality drift at 8~requests/s, whereas Preble-E2+\OurN preserves prefix reuse and achieves the lowest p95 TTFT and p95 E2E latency.}
    \label{fig:qwen4b_generalization}
    \vspace{-0.4cm}
\end{figure*}

\subsubsection{Four-Worker Qwen3-8B Scaling}
Fig.~\ref{fig:four_worker_scaling} and the upper block of Table~\ref{tab:scaling_generalization} evaluate four Qwen3-8B workers across $8$--$16$~requests/s. At $8$~requests/s, standalone \OurN lowers p95 E2E latency by $15.5\%$ ($2{,}494.3$ vs.\ $2{,}950.2$~ms) over Token Pressure. At $12$~requests/s (matching the per-worker contention of $6$~requests/s on two workers), \OurN reduces mean/p95/p99 TTFT by $3.6\%/4.4\%/3.6\%$, cuts p95 E2E latency by $28.5\%$ ($4{,}560.1$ vs.\ $6{,}374.1$~ms), and reduces peak active concurrency by $29.1\%$ ($25.4$ vs.\ $35.8$) while improving achieved throughput ($11.845$ vs.\ $11.589$~requests/s). At $14$~requests/s, \emph{Preble-E2+\OurN} reduces Preble-E2's p95 TTFT by $5.7\%$ ($482.5$ vs.\ $511.7$~ms) and p95 E2E latency by $1.8\%$ ($7{,}861.2$ vs.\ $8{,}009.2$~ms), while Preble-E2's sliding demand window dominates backlog control under deep saturation at $16$~requests/s.

\subsubsection{Qwen3-4B Generalization and Locality Drift}
Fig.~\ref{fig:qwen4b_generalization} and the lower block of Table~\ref{tab:scaling_generalization} examine Qwen3-4B on two workers. At $4$~requests/s, standalone \OurN cuts p95 E2E latency by $12.0\%$ ($1{,}248.9$ vs.\ $1{,}418.5$~ms) and lowers peak concurrency from $10.6$ to $7.6$ over Token Pressure. At $8$~requests/s, however, standalone \OurN illustrates the closed-loop locality-drift hazard analyzed in Section~III-D: because Qwen3-4B prefills rapidly, transient service-debt differentials frequently exceed idle cache-miss costs and divert requests onto cache-cold workers, lowering the prefix-token hit ratio from $99.4\%$ to $94.7\%$ and raising p95 TTFT to $356.8$~ms despite $8\times$ lower offline MAE. Integrating \OurN with Preble-E2 eliminates this drift ($99.1\%$ prefix-token hit ratio) and lowers Preble-E2's mean TTFT by $2.1\%$ ($133.7$ vs.\ $136.6$~ms), p95 TTFT by $2.9\%$ ($253.7$ vs.\ $261.3$~ms), and p95 E2E latency by $2.3\%$ ($2{,}187.5$ vs.\ $2{,}240.1$~ms).

\subsection{OOD Guard Ablation and System Overhead (RQ4)}
\label{subsec:eval_ablation}

\begin{figure*}[t]
    \centering
    \includegraphics[width=\textwidth]{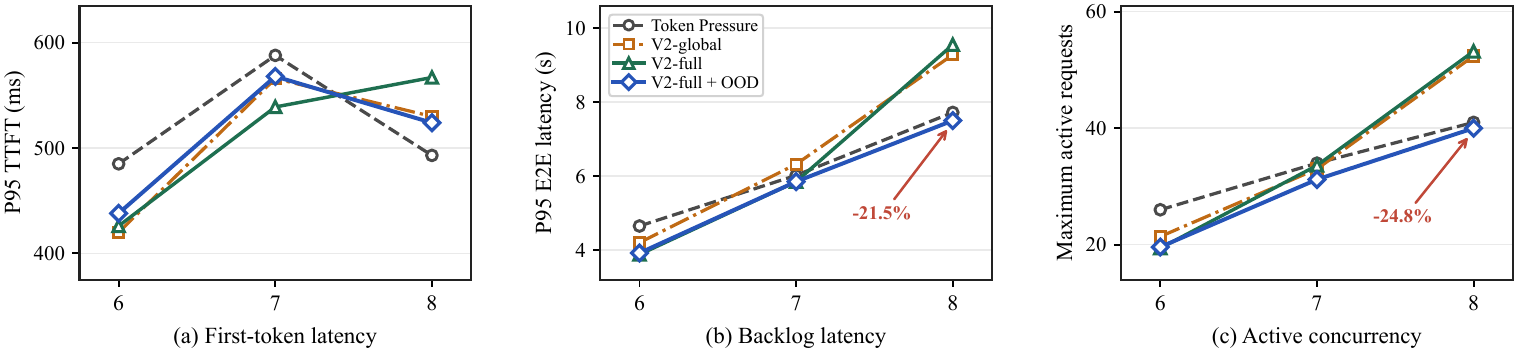}
    \vspace{-0.7cm}
    \caption{Online feature-subset and whole-decision OOD guard ablation on two Qwen3-8B workers ($6$--$8$~requests/s, five-run means). Full $51$-D shape/age statistics improve contention latency at $6$~requests/s, while the whole-decision OOD guard prevents overload backlog amplification at $8$~requests/s.}
    \label{fig:ood_ablation}
    \vspace{-0.3cm}
\end{figure*}

\subsubsection{Online Feature Progression and Whole-Decision OOD Guard}
Fig.~\ref{fig:ood_ablation} disentangles the online contributions of fine-grained shape/age statistics and the whole-decision OOD guard on Qwen3-8B. At $6$~requests/s (within $N_{\mathrm{cal}}=32$), expanding from the $10$-D global subset (\emph{V2-global}) to the full $51$-D \pressurethree vector (\emph{V2-full}) lowers p95 E2E latency from $4{,}164.1$ to $3{,}850.4$~ms ($3{,}900.0$~ms with the OOD guard enabled, versus $4{,}656.2$~ms under Token Pressure), showing that dispersion, tail, and request-age features improve online batch-drain decisions beyond offline MAE metrics alone. At $8$~requests/s, unguarded learned routing repeatedly encounters $N_i(t) > 32$, causing unconstrained extrapolation to inflate p95 E2E latency to $9{,}557.1$~ms and peak concurrency to $53.2$ while degrading throughput to $7.220$~requests/s. Activating the whole-decision OOD guard reduces p95 E2E latency by $21.5\%$ to $7{,}503.7$~ms, cuts peak concurrency by $24.8\%$ to $40.0$, and recovers $+7.9\%$ throughput ($7.789$~requests/s).

\begin{table}[t]
\caption{CPU Routing Overhead Across Cluster Sizes (P95, ms)}
\label{tab:overhead_scaling}
\centering
\begin{tabular*}{\columnwidth}{@{\extracolsep{\fill}}rcccc@{}}
\toprule
\textbf{Workers} & \textbf{Feature Build} & \textbf{Seq. Pred.} & \textbf{Full Decision} & \textbf{Batched Pred.} \\
\midrule
$2$  & $0.299$ & $6.607$   & $7.636$   & $2.649$ \\
$4$  & $0.417$ & $11.562$  & $11.044$  & $3.226$ \\
$8$  & $0.828$ & $22.955$  & $28.682$  & $3.618$ \\
$16$ & $2.102$ & $55.245$  & $40.982$  & $2.198$ \\
$32$ & $3.274$ & $80.116$  & $80.500$  & $4.357$ \\
$64$ & $8.145$ & $204.994$ & $222.046$ & $4.180$ \\
\bottomrule
\end{tabular*}
\vspace{-0.6cm}
\end{table}

\subsubsection{CPU Dispatch Latency, Memory, and Calibration Overhead}
Across closed-loop two-worker runs ($2$--$8$~requests/s), \OurN adds $3.50$--$5.75$~ms to router-side p95 dispatch time ($19.70$ vs.\ $13.95$~ms at $6$~requests/s), which is amortized more than $6\times$ by p95 TTFT savings ($-39.0$~ms) and over $110\times$ by p95 E2E latency reductions ($-633.9$~ms). Table~\ref{tab:overhead_scaling} benchmarks single-thread CPU scaling from $2$ to $64$ candidate workers ($8{,}192$-token prefix, $8$ active requests/worker): \pressurethree state construction requires only $0.299$--$0.417$~ms p95 for $2$--$4$ workers ($8.145$~ms at $64$ workers). While sequential per-worker tree evaluation scales linearly ($204.994$~ms at $64$ workers), batching all candidate vectors into a single matrix call keeps HGB inference nearly constant at $2.198$--$4.357$~ms up to $64$ workers.

Memory and calibration costs remain lightweight: router-local per-request state requires $16$~B of raw float64 state ($318.7$~B/request or $9.96$~KiB/worker at $32$ active requests in CPython), transient $51$-D feature vectors occupy $408$~B raw, and the serialized HGB model occupies $1.76$~MiB ($1.75$~MiB on Qwen3-4B). Offline calibration across $1{,}920$ states takes $3.16$~wall-clock hours on two A100 GPUs ($6.31$~GPU-hours total, plus $<26$~s CPU tree fitting), representing a one-time cost per serving configuration.

\section{Conclusion}
\label{sec:conclusion}

This paper identified and characterized \emph{load-state aliasing} in prefix-cached distributed LLM inference services, demonstrating empirically and analytically that coarse aggregate load scalars obscure batch-evolution interference under continuous batching. To address this problem, we presented \OurN, an online single-dispatch routing framework that orthogonally decouples idle cache-dependent base cost from execution-induced service debt. Using router-local request lifecycle metadata, \OurN encodes active worker workloads into \pressurethree---a sub-millisecond, permutation-invariant representation capturing aggregate pressure, cardinality, remaining-work distribution, and request age---paired with a whole-decision OOD fallback guard for overload robustness. Evaluations on vLLM across two- and four-GPU clusters with Qwen3-8B and independently recalibrated Qwen3-4B showed that \OurN lowers Qwen3-8B held-out scenario MAE from $175.0$ to $27.3$~ms, cuts contention-regime p95 TTFT by $8.7\%$, and reduces p95 E2E latency by $14.0\%$--$28.5\%$ over token-pressure routing. Moreover, composing \OurN with Preble-E2 prevents locality drift on fast-draining models, reducing p99 TTFT by up to $7.2\%$ and raising $300$-ms TTFT-SLO attainment from $69.3\%$ to $78.2\%$. Future work will explore passive online telemetry calibration to reduce offline profiling cost and extend shape-aware service-debt modeling to disaggregated prefill--decode architectures.

\bibliographystyle{IEEEtran}

\bibliography{IEEE_references}

\end{document}